\documentclass[11pt,journal,onecolumn]{IEEEtran}

\usepackage[T1]{fontenc}
\usepackage{amsmath,amssymb,booktabs,graphicx,tabularx,cite,url}
\usepackage[hmargin=1.15in,vmargin=1in]{geometry}
\usepackage{microtype}

\graphicspath{{figures/}}
\newtheorem{theorem}{Theorem}
\newcommand{\R}{\mathbb R}
\newcommand{\T}{^{\mathsf T}}
\newcommand{\norm}[1]{\left\lVert#1\right\rVert}

\newcommand{\diag}{\operatorname{diag}}
\newcommand{\conv}{\operatorname{conv}}
\newcommand{\vertx}{\operatorname{vert}}
\newcommand{\tr}{\operatorname{tr}}
\newcommand{\clip}{\operatorname{clip}}

\begin{document}

\title{Adaptive Directional Lipschitz Matrices for IOS-Assisted Coverage
in Underground Mines with Intermittent CSI}
\author{Muhammad Khalil}
\maketitle
\begin{abstract}
Receiver movement and blockage can change the channel gain between channel state information (CSI) updates in underground mines. The controller must decide whether one intelligent omni-surface (IOS) configuration can maintain coverage throughout this interval. An adaptive directional Lipschitz matrix (ADDL-M) bounds gain loss by retaining the signed linear change and bounding the residual gradient. The controller selects a diagonal matrix, a full matrix, or a bank of matrices according to the admissible amplitude and phase variations. A second-order extension (SO-ADDL-M) uses channel curvature to determine the largest state error certified for a given gain threshold. On ray-traced mine links with synthetic state trajectories, a joint gradient enclosure increases the guaranteed group coverage ratio from 36.33\% for rectangular ADDL-M to 39.09\%, a relative increase of 7.6\%. Both methods achieve 52.85\% coverage with the same neural predictor. Direct channel minimization gives a guaranteed ratio of 50.59\% for this two-component model. For four distributed IOSs in a channel surrogate with $\pm30^\circ$ phase and $\pm5\%$ amplitude uncertainty, SO-ADDL-M certifies a sampled extent of 4.68~m, 55.9\% above the single-anchor first-order result and equal to the partitioned result. In a separate model with assumed phase control and four-slot CSI updates, SO-ADDL-M and direct projection both achieve 3.47~m on average, about 5.5\% above the first-order gradient-box bound. The guarantees apply to sampled locations within the prescribed uncertainty region.

\end{abstract}


\section{Introduction}
Underground mines rely on wireless links to connect workers, vehicles, and monitoring equipment. Signals that travel along a tunnel can suffer substantial attenuation at a bend or junction \cite{zhou,jacksha,leinonen}. Intelligent omni-surfaces (IOSs) can redirect signals by reflection and transmission to serve receivers on either side of a surface \cite{zhang,zeng}. Recent studies have investigated learning-based control of reconfigurable intelligent surfaces (RISs) in tunnels \cite{chehri} and measured the coverage improvement obtained with an RIS in an underground mine \cite{nevala}.

A configuration that serves a receiver at one instant may cease to do so before the next channel state information (CSI) update. A moving vehicle, for example, can attenuate one propagation path and change its phase relative to the other paths. Acquiring CSI more frequently requires additional training resources, whose cost depends on the number of channel coefficients and the estimation method \cite{shamasundar}. The controller must therefore account for changes that occur while it holds the surface configuration fixed.

One approach schedules the next CSI observation according to the throughput loss caused by outdated CSI \cite{deb}. Another accounts for bounded or statistical channel estimation errors when designing transmissions to meet rate constraints \cite{zhourobust}. For spatial coverage, the bound in \cite{wangregion} relates the change in link strength between locations to the choice of sampling points and regional beamforming vectors. In a mine tunnel, the same setting may have to serve several locations while the channel changes between observations.

This leads to a practical question for the controller. \emph{How much can the channel state change before the selected IOS configuration can no longer guarantee coverage?} A CSI observation gives the current gain. The answer also depends on how the gain varies with amplitude and phase. Two state changes of the same magnitude can have opposite effects if one strengthens constructive interference and the other weakens it. For a group of receivers, a common configuration must preserve the gain margin of every link.

A scalar Lipschitz constant uses one sensitivity bound for all directions. A Lipschitz matrix allows different sensitivities along different directions \cite{hokanson}. Matrix inequalities, ellipsoidal enclosures, and interval derivative bounds provide tools for constructing such bounds \cite{boyd,ellcalc,rall}. A bound on the absolute gain change, however, assigns the same loss allowance to opposite displacements. Keeping the sign of the linear change can reduce that allowance. A further reduction is possible when the largest amplitude and phase derivatives cannot occur together.

We use these properties to construct an adaptive directional Lipschitz matrix (ADDL-M). The controller tests each action over the admissible region and uses a forecast to rank the actions that pass. The three contributions are as follows.
\begin{itemize}
\item We separate the signed linear change in gain from the residual gradient. A diagonal contact test determines when one diagonal matrix attains the worst signed loss allowed by a gradient box. When the test fails, we give a finite construction for a full matrix and evaluate the smaller of the two bounds over all admissible displacements.
\item We enclose the amplitude and phase derivatives jointly and reduce a planar minimum-trace fit to a problem of enclosing disks \cite{fischer}. The resulting selection rule accounts for changes in the preferred matrix before the displacement is known.
\item The second-order extension (SO-ADDL-M) uses multipath curvature to bound gain loss. Inverting this bound gives the largest certified uncertainty radius for a common configuration across receivers or sampled stations.
\end{itemize}
We compare the matrix bounds with direct gradient and channel calculations on ray-traced mine links. We then evaluate distributed IOSs along a sampled route and examine how the CSI update period affects the realized coverage extent.

\section{System Model and Coverage Requirement}
\subsection{Channel model and state variables}
\begin{figure}[!t]
 \centering\includegraphics[width=\columnwidth]{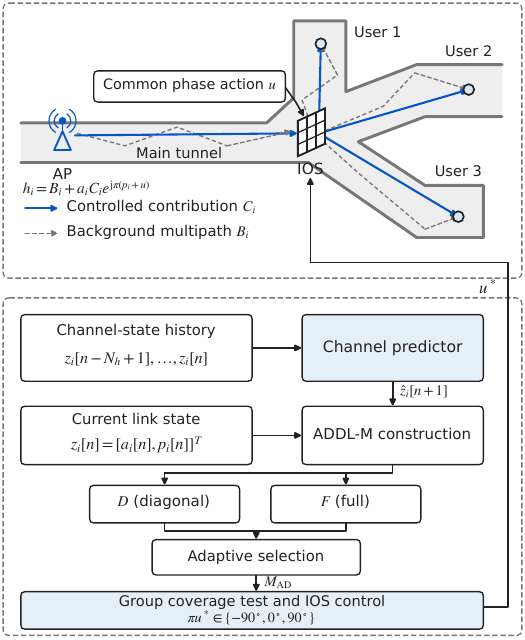}
\caption{IOS-assisted group coverage in a mine tunnel. The upper panel shows the two propagation components. The controller uses $N_h$ observations through slot $n$ to predict $\hat z_i[n+1]$ and selects a common action $u^*$. The phase shift is $\pi u^*$.}
 \label{fig:system_model}
\end{figure}

Fig.~\ref{fig:system_model} shows an access point (AP) serving receivers in interconnected mine tunnels. The IOS applies one phase action to all receivers. We first consider a two-component link and later extend the model to several controlled paths.
For receiver $i$, ray $\ell$ has path loss $\mathrm{PL}_{i\ell}$ in decibels and phase $\phi_{i\ell}$ in radians. Its complex coefficient is $10^{-\mathrm{PL}_{i\ell}/20}e^{-\mathrm j\phi_{i\ell}}$, where $\mathrm j=\sqrt{-1}$. Let $C_i$ be the coefficient of the strongest ray and $B_i$ the sum of the remaining coefficients. Ties are resolved by the order of the rays in the data. For state $z_i=(a_i,p_i)\T$ and common action $u$, the channel coefficient and power gains are

\begin{gather}
 h_i(z_i,u)=B_i+a_iC_i e^{\mathrm j\pi(p_i+u)}, \label{eq:channel}\\
 \kappa_i=(|B_i|+|C_i|)^2>0,\quad
 g_i=\frac{|h_i|^2}{\kappa_i},\quad G_i=|h_i|^2. \label{eq:gain}
\end{gather}
Here $a_i\ge0$ scales the amplitude of the controlled component, and $p_i$ is its residual phase in units of $\pi$. The action adds a phase shift $\pi u$. The power gain $G_i$ is expressed on the physical scale, and $g_i$ is normalized by the maximum coherent gain at $a_i=1$. The receiver location fixes $B_i$ and $C_i$ throughout each trajectory. Controlling the strongest ray in \eqref{eq:channel} is a modeling assumption. Its relation to an installed IOS would require measurements of the complex field for each action.

The group study observes the two state coordinates at each decision. The distributed-IOS study observes the time-varying state only at scheduled updates and holds the selected action between them. Both studies use a fixed offline spatial model. A rectangular uncertainty region permits simultaneous amplitude and phase changes without requiring statistical independence.

\subsection{State uncertainty and coverage threshold}
To assess coverage before the next state is observed, let $z$ be the current state, $E$ the set of admissible next states, $P=E-z$ the displacement set, $d\in P$ an admissible displacement, and $K$ a convex set containing $z$ and $E$. If $\beta$ bounds the loss $g(z,u)-g(z+d,u)$ for all $d\in P$, a lower bound on the physical-scale power gain is
\begin{equation}
 \underline G_i(u)=\kappa_i[\,g_i(z_i,u)-\beta_i(u)\,]_+,\qquad
 [x]_+=\max(x,0).                                            \label{eq:floor}
\end{equation}
For a common power-gain threshold $\Gamma>0$, the controller certifies group coverage if $\min_i\underline G_i(u)\ge\Gamma$. A lower bound below $\Gamma$ leaves coverage undecided. The guaranteed group coverage ratio (GCR) is the percentage of group-slot and threshold pairs that pass this test. The achieved coverage ratio (ACR) counts the percentage of the same pairs for which all receivers meet $\Gamma$ at their modeled next states under the selected action. At one threshold, the denominator is the number of group slots.

\subsection{Why a directional matrix is used}
Two links with the same gain at the observed state $z_0$ can respond differently to the same displacement. A directional bound describes how much of the current gain margin a given displacement can consume.

For a fixed action $u$, let $m=G(z_0,u)-\Gamma\ge0$ denote the physical-scale gain margin. Suppose a verified scalar bound $L$ and a verified positive semidefinite (PSD) matrix $M_G$ satisfy
\begin{align}
 |G(z_0+d,u)-G(z_0,u)|&\le L\norm{d},\\
 |G(z_0+d,u)-G(z_0,u)|&\le\sqrt{d\T M_G d}.
\end{align}
The corresponding sufficient coverage regions are
\begin{align}
 \mathcal S_L&=\{d:z_0+d\in K,\ L\norm{d}\le m\},\\
 \mathcal S_{M_G}&=\{d:z_0+d\in K,\ d\T M_G d\le m^2\}.
 \label{eq:saferegion}
\end{align}
For $L=\sqrt{\lambda_{\max}(M_G)}$, $\mathcal S_L\subseteq\mathcal S_{M_G}$. A positive definite $M_G$ gives principal radii $m/\sqrt{\lambda_j(M_G)}$ before intersection with $K$. A singular matrix leaves the displacement unrestricted along its nullspace within $K$. If the eigenvalues differ and $K$ extends beyond the scalar region in a less sensitive direction, the inclusion can be strict. An independently optimized scalar bound may differ from this spectral choice.
\begin{figure*}[!t]
 \centering\includegraphics[width=.96\textwidth]{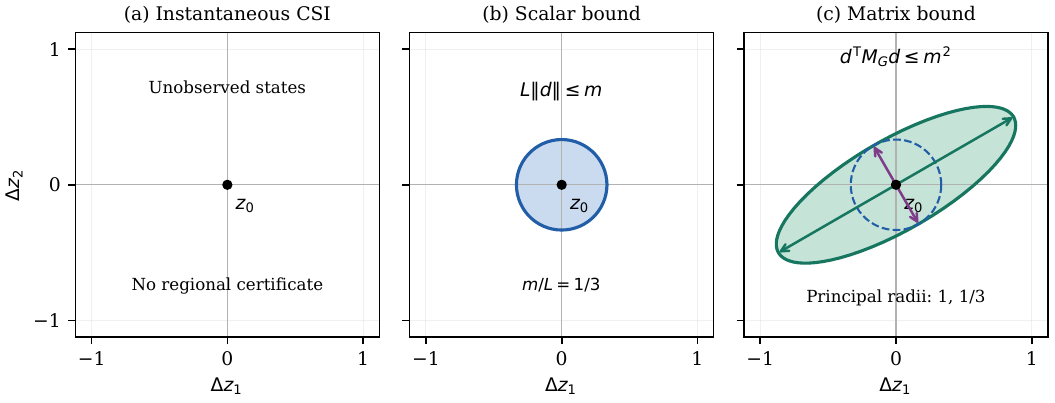}
\caption{Coverage regions in scaled state coordinates. (a) CSI gives the reference state. (b) The scalar bound uses $L=\sqrt{\lambda_{\max}(M_G)}$. (c) The matrix allows larger displacements along the less sensitive direction. The example uses $m=1$, $d=\Delta z$, and eigenvalues 1 and 9.}
 \label{fig:coverage_geometry}
\end{figure*}
In Fig.~\ref{fig:coverage_geometry}, the scalar bound allows a displacement of $1/3$ in any direction. The matrix allows a displacement of 1 along the less sensitive principal axis. For each candidate action the controller checks whether the entire displacement set lies in the coverage region of every receiver. The next section refines this test by retaining the sign of the gain change and then accounting for curvature.

\section{Adaptive Directional Lipschitz Matrices}
For each action we first bound the gain change in a given direction. We then maximize the loss bound over all admissible displacements. This order matters because the matrix giving the smaller bound can change with direction.
\subsection{Signed gain change and residual-gradient bound}
To derive the gain-loss bound for a fixed link and action, we suppress the receiver and action indices. Write $B^*C=\rho e^{\mathrm j\psi}$ and $\theta=\psi+\pi(p+u)$. If $\rho=0$, any value of $\psi$ gives the same result. Differentiation gives
\begin{equation}
 \nabla g=\frac{2}{\kappa}
 \begin{bmatrix}a|C|^2+\rho\cos\theta\\-\pi a\rho\sin\theta\end{bmatrix}.
                                                               \label{eq:gradient}
\end{equation}
For a rectangular $K$, the amplitude limits and the extrema of sine and cosine bound both components of \eqref{eq:gradient}. The four products of the amplitude and sine limits bound $a\sin\theta$. Let $V=[\underline v,\overline v]$ be the resulting gradient box, $\mu=(\underline v+\overline v)/2$ its midpoint, and $r=(\overline v-\underline v)/2$ its half-width vector. The residual gradients lie in $W=V-\mu$. The argument below applies to any continuously differentiable gain with a verified gradient enclosure on $K$.

Let each matrix $M$ in a finite bank satisfy
\begin{equation}
          M\succeq ww\T\quad (w\in\vertx W),\qquad
          q_M(d)=\sqrt{d\T M d}.                               \label{eq:lmi}
\end{equation}
For each vertex, \eqref{eq:lmi} is equivalent to requiring $|w\T d|\le q_M(d)$ in every direction. Linearity extends this bound to the convex hull of the vertices. Integrating the gradient along $z+\tau d$, $0\le\tau\le1$, gives
\begin{align}
 |g(z+d)-g(z)-\mu\T d| &\le \min_M q_M(d), \label{eq:signed}\\
 g(z)-g(z+d)&\le -\mu\T d+\min_M q_M(d).        \label{eq:loss}
\end{align}
The term $\mu\T d$ retains the sign of the linear change. The matrix bounds only the residual. A negative right-hand side in \eqref{eq:loss} guarantees an increase in gain. Setting $\mu=0$ and $W=V$ recovers the unsigned bound.

For a rectangular gradient enclosure, the midpoint $\mu$ has the following property. For any proposed slope $c_\mu$,
\begin{equation}
 \sup_{v\in V}|(v-c_\mu)\T d|=r\T|d|+|(\mu-c_\mu)\T d|.                 \label{eq:mid}
\end{equation}
The projection of $V$ onto $d$ is an interval with midpoint $\mu\T d$ and half-width $r\T|d|$. Thus the midpoint minimizes the maximum absolute residual projection in every direction \cite{rall}. We next ask when a diagonal matrix can bound this residual without increasing the worst loss over $P$.

\subsection{When one diagonal matrix is sufficient}
For $P=\prod_j[d_j^-,d_j^+]$, the worst signed loss permitted by the gradient box is
\begin{equation}
 H=\sum_j \max_{\xi\in\{d_j^-,d_j^+\}}\{-\mu_j\xi+r_j|\xi|\}.
                                                               \label{eq:H}
\end{equation}
The maximum separates by coordinate because both the gradient enclosure and the displacement region are boxes. Choose a maximizing endpoint $d_j^*$ for each coordinate. Break ties by choosing the endpoint with the larger absolute displacement. Restrict the residual calculation to coordinates with $r_j>0$ and set the other diagonal entries to zero. The affine terms for the inactive coordinates still enter \eqref{eq:H}.

\begin{theorem}[Diagonal contact]\label{th:contact}
Suppose $|d_j^*|>0$ for every active residual coordinate. Put $\tau_*=\sum_j r_j|d_j^*|$ and define
\begin{equation}
 (D_*)_{jj}=\frac{\tau_* r_j}{|d_j^*|}\quad(r_j>0).               \label{eq:contact}
\end{equation}
Among feasible diagonal matrices on the active coordinates, one attains $H$ as its worst-case loss over $P$ if and only if
\begin{equation}
       -\mu\T d+q_{D_*}(d)\le H\quad(d\in\vertx P).             \label{eq:test}
\end{equation}
The active diagonal entries in \eqref{eq:contact} are then necessary.
\end{theorem}
\begin{IEEEproof}
A feasible diagonal matrix $D_q=\diag(q_j)$ has $q_j>0$ on the active coordinates. Rescaling the ellipsoid to a unit ball shows that the matrix encloses the residual box exactly when $\sum_jr_j^2/q_j\le1$. Consequently,
\[
 \left(\sum_j r_j|d_j^*|\right)^2
 \le \left(\sum_j r_j^2/q_j\right)\sum_j q_j(d_j^*)^2
 \le \sum_j q_j(d_j^*)^2.
\]
At a corner that already attains $H$, an exact bound requires equality in both inequalities. The equality conditions give \eqref{eq:contact}. Those entries satisfy the containment condition and give equality at $d^*$. The sum of the affine function and the seminorm is convex, so its maximum on $P$ is attained at a vertex. This proves \eqref{eq:test}.
\end{IEEEproof}

Equation~\eqref{eq:contact} gives the outer ellipsoid tangent to a sum of coordinate segments in direction $d^*$ \cite{ellcalc}. Theorem~\ref{th:contact} makes this contact necessary for exactness and tests the remaining corners. For a box symmetric about zero, all corners have the same absolute coordinates, so the test passes when the active widths are positive. If all $r_j=0$, the affine term is exact. If an active $d_j^*$ vanishes, we use the bank below without invoking the converse.

The value $H$ is available directly from \eqref{eq:H}. A matrix that attains $H$ also bounds the loss for other displacements in the same enclosure. If the test fails under the theorem's hypotheses, no single diagonal matrix is exact. A full matrix may reduce the excess loss.

\subsection{A finite construction for the full matrix}
We construct two candidates when diagonal contact is unavailable. For a residual polytope in $N_z$ dimensions, put $b_j=\max_{w\in\vertx W}|w_j|$. The diagonal candidate is
\begin{equation}
 D=\left(\sum_j b_j\right)\diag(b_1,\ldots,b_{N_z}).                \label{eq:D}
\end{equation}
Weighted Cauchy--Schwarz gives \eqref{eq:lmi}. For a box, a single corner attains all $b_j$. Minimizing $\sum_j q_j$ subject to the diagonal containment condition in Theorem~\ref{th:contact} then gives \eqref{eq:D}, the minimum-trace diagonal matrix in the chosen units.

A full matrix also allows cross terms. In two dimensions, choose independent design directions $s_{D,1},s_{D,2}$ and weights $\omega_1,\omega_2>0$. For $A=[s_{D,1}/\omega_1\;\;s_{D,2}/\omega_2]$ and $N_v$ residual vertices $w_i$, solve
\begin{equation}
 \begin{aligned}
 &\underset{F}{\mathrm{minimize}}\quad \max_{k=1,2}(A\T F A)_{kk}\\
 &\text{subject to}\quad F\succeq w_i w_i\T,\quad i=1,\ldots,N_v.
 \end{aligned} \label{eq:full}
\end{equation}
The design directions specify which widths enter the objective. The constraints preserve the bound in every direction.

\begin{theorem}[Finite two-direction fit]\label{th:finite}
For each residual vertex, apply the orthogonal transformation
\[
 T_0=\frac{1}{\sqrt{2}}\begin{bmatrix}1&1\\1&-1\end{bmatrix}
\]
to $A\T w_i$. Form $\xi_i\in\R_+^2$ by squaring the two entries of $T_0\T A\T w_i$. Choose $(X,Y)$ in $\conv\{\xi_i\}$ to maximize $\sqrt X+\sqrt Y$ and set $s_{\rm fit}=\sqrt X+\sqrt Y$. The optimal squared width and a minimizing matrix are
\begin{align}
 t_{\rm dir,*}&=s_{\rm fit}^2/2,\quad \Lambda=\diag(s_{\rm fit}\sqrt X,s_{\rm fit}\sqrt Y),\\
 F&=A^{-\mathsf T}T_0\Lambda T_0\T A^{-1}.                     \label{eq:finite}
\end{align}
If a coordinate is zero throughout the hull, its corresponding diagonal entry in $\Lambda$ is zero.
\end{theorem}
\begin{IEEEproof}
In $A\T F A$, increasing the smaller diagonal entry to match the larger one preserves feasibility and the objective value. The resulting matrix has equal diagonal entries $t_{\rm dir}$ and is diagonalized by $T_0$. Its eigenvalues $\lambda_+,\lambda_-$ sum to $2t_{\rm dir}$. When both eigenvalues are positive, feasibility requires $x/\lambda_++y/\lambda_-\le1$ at every point $(x,y)$ in the hull. Cauchy--Schwarz yields $2t_{\rm dir}\ge(\sqrt X+\sqrt Y)^2$. At a maximizer with $X,Y>0$, the first-order condition along a segment to any point $(x,y)$ in the hull gives
\[
 \frac{x-X}{\sqrt X}+\frac{y-Y}{\sqrt Y}\le0.
\] The eigenvalues in \eqref{eq:finite} therefore satisfy every containment constraint and attain the lower bound. 

If each coordinate is positive at some point in the hull, a maximizer has both coordinates positive by the one-sided slope of the square root at zero. If the hull lies on a single axis, the largest coordinate on that axis gives the required nonzero eigenvalue. If the hull contains only the origin, the result is $F=0$.
\end{IEEEproof}

Since the objective increases in both coordinates, the maximizer lies on the hull boundary. On each segment, check the endpoints and any interior stationary point. Testing all pairs covers every edge, including a degenerate hull, and requires at most six pairs for four vertices. The finite search exploits the two-dimensional structure of \eqref{eq:full}.

\subsection{Matrix selection before the next observation}
A diagonal matrix can give the tighter bound in one direction and a full matrix in another. For an observed $d$, the bank uses $D$ when $d\T(F-D)d\ge0$ and $F$ otherwise. The excess from using $D$ alone is bounded by
\begin{equation}
 0\le q_D(d)-\min(q_D(d),q_F(d))
 \le \sqrt{[d\T(D-F)d]_+}.                                    \label{eq:lossgap}
\end{equation}
This follows from $\sqrt{x}-\sqrt{y}\le\sqrt{x-y}$ for $x\ge y\ge0$. For a gradient box, every feasible width is at least $r\T|d|$. Thus $F$ can be skipped if $q_D(d)-r\T|d|\le\varepsilon_{\rm sel}$. Over $P$, the corresponding test is $\max_{d\in P}[-\mu\T d+q_D(d)]-H\le\varepsilon_{\rm sel}$. The corresponding loss in the physical gain bound is at most $\kappa\varepsilon_{\rm sel}$.

When $d$ is still unknown and diagonal contact fails, let $f_M(d)=-\mu\T d+q_M(d)$. The direction-dependent and fixed-matrix loss bounds are
\begin{align}
 \beta_{\rm bank}&=\max_{d\in P}\min\{f_D(d),f_F(d)\},           \label{eq:bank}\\
 \beta_{\rm fixed}&=\min_{M\in\{D,F\}}\max_{d\in P} f_M(d).
\end{align}
Because either matrix is valid on all of $K$, $H\le\beta_{\rm bank}\le\beta_{\rm fixed}$. The inequalities can be strict. The maximum in \eqref{eq:bank} cannot in general be computed using only the corners of $P$.

\begin{theorem}[Finite prospective bound]\label{th:sector}
In two dimensions, \eqref{eq:bank} equals the maximum over the rectangle vertices, the intersections of its edges with the switching lines $d\T(F-D)d=0$, and the origin if it lies in $P$. When $F-D$ is semidefinite, the maximum can be computed using only one matrix and the rectangle vertices.
\end{theorem}
\begin{IEEEproof}
An indefinite real symmetric quadratic form in two variables vanishes on two lines through the origin. They divide the plane into convex sectors. Within each sector, the same matrix gives the smaller quadratic form. The corresponding $f_M$ is convex, so it attains its maximum at a vertex of the sector clipped to $P$. Such a vertex is a rectangle corner, a line–edge intersection, or the origin. If a switching line coincides with an edge, the endpoints of that edge suffice. The same argument on a segment covers a degenerate rectangle.
\end{IEEEproof}

For example, take $P=[0,1]^2$, $\mu=0$, $D=I$, and $F=(2,-1)\T(2,-1)$, where $(2,-1)$ is a row vector. The largest corner value of the lower envelope is $1$. The edge point $(1,3/4)$ gives the true maximum $5/4$, while the fixed-member bound is $\sqrt2$. Using only the corners would underestimate the maximum.

Let $\mathcal C$ denote success of the diagonal test, including the exactly affine case with $D_*=0$. Put $\Delta_F(d)=d\T(F-D)d$. The matrix selected at slot $n$ for action $u$ and endpoint region $E$ is
\begin{equation}
 \boxed{\displaystyle M_{\rm AD}(d)=
 \begin{cases}
 D_* & \mathcal C,\\
 D & \mathcal C\text{ fails and }\Delta_F(d)\ge0,\\
 F & \mathcal C\text{ fails and }\Delta_F(d)<0 .
 \end{cases}}                                                   \label{eq:policyM}
\end{equation}
For a given action and region, Theorem~\ref{th:contact} or \ref{th:sector} gives the maximum of $-\mu\T d+q_{M_{\rm AD}(d)}(d)$ over $E-z$. The controller can therefore test the action before observing the next state.

\begin{figure*}[!t]
 \centering\includegraphics[width=.98\textwidth]{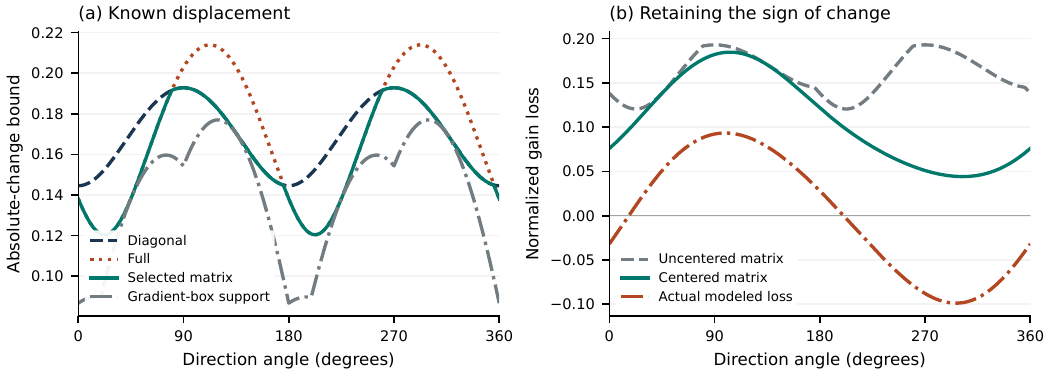}
\caption{Directional bounds for source 35 and receiver 1 with $u=0$. A displacement of length 0.1 rotates about the center of the state rectangle. (a) Bounds on absolute gain change. (b) Signed gain loss along the same circle. Negative loss corresponds to a gain increase.}
 \label{fig:direction}
\end{figure*}

Fig.~\ref{fig:direction} shows how the two matrix bounds vary as the displacement rotates. Retaining the signed term separates directions in which gain increases from those in which it decreases. The smaller of the two matrix widths is even and positively homogeneous but need not satisfy the triangle inequality. Coverage here concerns endpoints. A path crossing a blockage discontinuity would also require a bound on the gain jump. The supplementary material gives the geometric details.

\subsection{Rectangular specialization and joint gradient enclosure}
For a centered gradient box, let $x=r_1$, $y=r_2$ and use equally weighted directions $s_{D,1}=(1,0)\T$ and $s_{D,2}=(1,1)\T/\sqrt{2}$. The solution in \eqref{eq:finite} reduces to
\begin{equation}
 F=\begin{cases}
 (x^2+y^2)I_2,&x\ge y,\\
 D+\dfrac{y^2-x^2}{2}\begin{bmatrix}1&-1\\-1&1\end{bmatrix},&y>x.
 \end{cases} \label{eq:boxfast}
\end{equation}
For $y>x$, $F-D\succeq0$, so the width of $D$ is never larger. For $x\ge y$, the controller compares $D$ with $(x^2+y^2)I_2$. Thus, for these directions, the rectangular bank needs only diagonal matrices. The derivation is given in the supplementary material.

\begin{figure}[!t]
 \centering\includegraphics[width=\columnwidth]{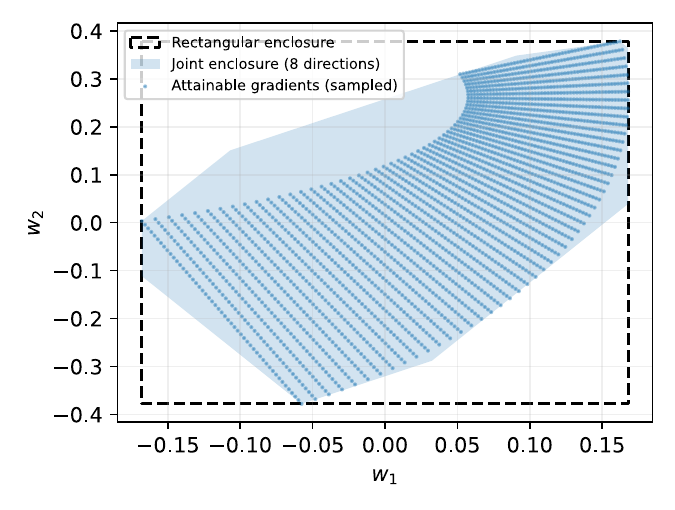}
 \caption{Rectangular and eight-strip joint enclosures of the residual gradient for one tunnel link. Samples illustrate the gradient dependence. The strip extrema determine containment.}
 \label{fig:joint}
\end{figure}

A box may combine derivative values that cannot occur together. To retain their dependence, we bound projections of \eqref{eq:gradient} along $v_k=(\cos(k\pi/N_{\rm dir}),\sin(k\pi/N_{\rm dir}))\T$, $k=0,\ldots,N_{\rm dir}-1$, for even $N_{\rm dir}\ge2$. Intersecting the resulting strips gives
\begin{align}
 \ell_k^J&=\min_{z'\in K}v_k\T\nabla g(z')-v_k\T\mu,\\
 u_k^J&=\max_{z'\in K}v_k\T\nabla g(z')-v_k\T\mu,\\
 W_J&=W\cap\bigcap_{k=0}^{N_{\rm dir}-1}
 \{w:\ell_k^J\le v_k\T w\le u_k^J\}. \label{eq:joint}
\end{align}
The extrema can be evaluated without a grid search for the channel in \eqref{eq:channel}. For $v=(v_a,v_p)\T$,
\begin{equation}
 v\T\nabla g=\frac{2}{\kappa}\left[a|C|^2v_a+
 \rho(v_a\cos\theta-\pi a v_p\sin\theta)\right]. \label{eq:jointgrad}
\end{equation}
At fixed phase, this expression is affine in $a$, so it suffices to check the two amplitude endpoints. At each endpoint, the sinusoidal term has magnitude $\rho\sqrt{v_a^2+\pi^2 a^2v_p^2}$ and a known phase offset. The phase endpoints and stationary points give its exact range. This construction applies to the rectangular region $K$ containing the current and admissible endpoint states. The coordinate directions recover the original box limits. By construction,
\begin{equation}
 \{\nabla g(z')-\mu:z'\in K\}\subseteq W_J\subseteq W.
 \label{eq:jointcontain}
\end{equation}
Fig.~\ref{fig:joint} shows how the strips remove combinations of derivatives excluded by \eqref{eq:jointgrad}. The polygon may still contain unattainable gradients. We keep the box midpoint $\mu$ for comparison and apply \eqref{eq:loss} to the vertices of $W_J$. The midpoint property in \eqref{eq:mid} and the contact test are specific to the box.

\subsection{Minimum-trace fit for the joint enclosure}
The two-direction fit emphasizes selected displacements. An alternative is to minimize the sum of the squared widths along the coordinate axes. For the $N_v$ vertices of $W_J$, this gives
\begin{equation}
 F_T=\arg\min_F\tr(F),\qquad F\succeq w_iw_i\T,\quad i=1,\ldots,N_v.
 \label{eq:tracejoint}
\end{equation}
We write a symmetric planar matrix in terms of its trace $t$ and two coefficients $\eta=(\eta_1,\eta_2)\T$ as
\begin{equation}
 F(t,\eta)=\frac12\begin{bmatrix}t+\eta_1&\eta_2\\\eta_2&t-\eta_1\end{bmatrix}.
 \label{eq:traceparam}
\end{equation}
Put $R_i=\norm{w_i}^2$ and $c_i=(w_{i1}^2-w_{i2}^2,2w_{i1}w_{i2})\T$, so $\norm{c_i}=R_i$. The smaller eigenvalue of $F-w_iw_i\T$ is $(t-R_i-\norm{\eta-c_i})/2$. Thus \eqref{eq:tracejoint} is equivalent to
\begin{equation}
 t^*=\min_{\eta\in\R^2}\max_i\{R_i+\norm{\eta-c_i}\}. \label{eq:disk}
\end{equation}
The objective in \eqref{eq:disk} is the radius of the smallest disk containing the disks with centers $c_i$ and radii $R_i$ \cite{fischer}. The planar trace formulation is also related to the dual problem in \cite{deconinck}. We use the disk geometry to identify the active constraints.

\begin{theorem}[Finite planar trace fit]\label{th:trace}
An optimum of \eqref{eq:disk} is supported by at most three disk constraints. The following candidates suffice after checking global feasibility. For one constraint, use $(t,\eta)=(R_i,c_i)$. For two distinct centers, let $d_{ij}=\norm{c_j-c_i}$ and use
\begin{align}
 t_{ij}&=(R_i+R_j+d_{ij})/2,\\
 \eta_{ij}&=c_i+\frac{t_{ij}-R_i}{d_{ij}}(c_j-c_i). \label{eq:pair}
\end{align}
For three noncollinear centers, solve
\begin{equation}
 \begin{bmatrix}(c_j-c_i)\T\\(c_k-c_i)\T\end{bmatrix}\zeta
 =\begin{bmatrix}R_j-R_i\\R_k-R_i\end{bmatrix}.
\end{equation}
For $\norm \zeta<1$, the candidate is
\begin{equation}
 t_{ijk}=\frac{2(R_i-c_i\T \zeta)}{1-\norm \zeta^2},\qquad \eta_{ijk}=t_{ijk}\zeta.
 \label{eq:triple}
\end{equation}
Use only triples that satisfy the original unsquared equalities and the global containment constraints and for which $\eta_{ijk}\in\conv\{c_i,c_j,c_k\}$. Recover $F_T=F(t^*,\eta^*)$ from \eqref{eq:traceparam}.
\end{theorem}
\begin{IEEEproof}
The convex objective is continuous and coercive. At its minimizer, the convex hull of the subgradients of the active terms contains zero, and at most three subgradients are needed to express zero as a convex combination in the plane. If an active center equals $\eta$, the subdifferential of the corresponding term contains zero, and one constraint suffices. Otherwise, the subgradients are unit vectors. Two suffice when they point in opposite directions, which gives \eqref{eq:pair}. The triangle inequality gives $|R_i-R_j|\le d_{ij}$. If the active centers are collinear, at most two constraints suffice. 

For three noncollinear centers, subtract the squared active equalities using $\norm{c_i}^2=R_i^2$ to obtain $\eta=t\zeta$. Substitution gives \eqref{eq:triple}. A feasible matrix is positive definite when the residuals span the plane, so $t>\norm \eta$. If the residuals span a line, the largest-norm residual supplies a rank-one optimum. All-zero residuals give zero. For a triple with positive distances, barycentric coefficients $\alpha_i$ of $\eta$ give stationarity weights proportional to $\alpha_i\norm{\eta-c_i}$. The corresponding weighted subgradients sum to zero. Global feasibility then proves optimality.
\end{IEEEproof}

We fit a diagonal matrix to the same polygon. For a diagonal ratio $\varrho>0$, the smallest feasible diagonal entries are given by
\[
\begin{aligned}
 \mathcal A(\varrho)&=\max_i(w_{i1}^2+\varrho w_{i2}^2),\\
 D_J(\varrho)&=\diag(\mathcal A(\varrho),\mathcal A(\varrho)/\varrho).
\end{aligned}
\] We minimize the worst signed loss at the corners of $P$ over $\log\varrho\in[-40,40]$, treating axes of zero residual width separately. The scalar objective is convex in $\log\varrho$ because each nonzero width is log-convex and the drift is fixed. With $D_J$ denoting the resulting matrix, the selection rule becomes
\begin{equation}
 M_J(d)=\begin{cases}
 D_J,&d\T(F_T-D_J)d\ge0,\\
 F_T,&\text{otherwise}.
 \end{cases} \label{eq:jointbank}
\end{equation}
Theorem~\ref{th:sector} now applies to $D_J$ and $F_T$. A minimum trace need not minimize the worst signed loss. We therefore evaluate both full-matrix objectives with the same polygon and diagonal candidate.

\subsection{Computational complexity}
Equation~\eqref{eq:boxfast} costs $O(1)$ for a box. For the joint enclosure, the $2N_{\rm dir}$ half-planes give at most $2N_{\rm dir}$ distinct vertices in the nondegenerate case. The implementation checks each pairwise intersection against all half-planes. Each of the $I_d$ diagonal search iterations scans $N_v$ vertices, including any padding. The trace fit tests the largest pair or singleton lower bound against all constraints. If this test fails, up to $O(N_v^3)$ triples require $O(N_v)$ checks each. The switching test has constant cost in two dimensions. The total cost per region is
\begin{equation}
 C_J=O(N_{\rm dir}^3+I_dN_v)+\begin{cases}
 O(N_v^2),&\text{pair test succeeds},\\
 O(N_v^4),&\text{otherwise}.
 \end{cases} \label{eq:complexity}
\end{equation}
The trace search stores $O(N_v)$ values. Equation~\eqref{eq:complexity} describes the implemented enumeration. For $N_{\rm rx}$ receivers and $N_{\rm act}$ actions, hard and forecast bounds require at most $2N_{\rm rx}N_{\rm act}$ region calculations. Ranking at $N_{\rm th}$ thresholds adds $O(N_{\rm rx}N_{\rm act}+N_{\rm act}N_{\rm th})$ operations.

\subsection{Second-order directional extension}
With several controlled paths, the phase differences determine how rapidly the gradient changes. We now use the gradient at the reference state, called the anchor, and bound the curvature along each displacement. Let $g(\cdot,u)$ be twice continuously differentiable on a convex region $\mathcal B$ containing $z$ and $z+P$. Suppose $Q\succeq0$ satisfies $-Q\preceq\nabla^2g(x,u)\preceq Q$ on $\mathcal B$. Define $\mu_2=\nabla g(z,u)$, $R^2=\max_{d\in P}d\T Qd$, and $M_\tau=\tau^2R^2Q$ for $0\le\tau\le1$.
\begin{theorem}[Directional curvature enclosure]\label{th:curvature}
For $d\in P$, $M_\tau$ encloses the residual gradient $\nabla g(z+\tau d,u)-\mu_2$. Moreover, a direction-specific choice $R_d^2=d\T Qd$ gives
\begin{equation}
 g(z+d,u)\ge g(z,u)+\mu_2\T d-\tfrac12 d\T Qd.\label{eq:second}
\end{equation}
The same quadratic lower bound holds with $Q_-$ in place of $Q$ if $Q_-\succeq0$ and $\nabla^2g(x,u)\succeq-Q_-$ on $\mathcal B$.
\end{theorem}
\begin{IEEEproof}
Let $\mathcal H=\nabla^2g(x,u)$. The two-sided bound gives $\ker Q\subseteq\ker\mathcal H$. On the range of $Q$, the scaled Hessian has spectral norm at most one. Hence
\[
 |w\T\mathcal H d|\le\sqrt{w\T Qw}\sqrt{d\T Qd}.
\] Integrating along the segment bounds the absolute residual projection by $\tau\sqrt{w\T Qw}\sqrt{d\T Qd}$, which proves containment by $M_\tau$. Integrating again gives the penalty $R\sqrt{d\T Qd}/2$, or $d\T Qd/2$ with $R_d$. In the one-sided case the integral Taylor remainder is at least $-\int_0^1(1-\tau)d\T Q_-d\,d\tau$.
\end{IEEEproof}

At a given displacement, the larger of the first- and second-order lower bounds remains valid. The same holds for the larger of their separately computed regional minima. The quadratic lower bound is concave in $d$, so a vertex attains its minimum on a polytope. The true gain may attain its minimum in the interior.

To compute the curvature matrices for multipath channels, first consider a phase-only channel written as $g(x,u)=c_0+\sum_e A_e\cos(\theta_e+k_e\T x)$, where $c_0$ is constant in $x$, $A_e\ge0$ is the harmonic amplitude, $\theta_e$ is its phase offset, and $k_e$ is its phase-direction vector. The coefficients may depend on the action. Valid two-sided and one-sided matrices are
\begin{align}
 Q&=\sum_e A_e\max_{x\in\mathcal B}|\cos(\theta_e+k_e\T x)|k_ek_e\T,\\
 Q_-&=\sum_e A_e[\max_{x\in\mathcal B}\cos(\theta_e+k_e\T x)]_+k_ek_e\T.\label{eq:onecurv}
\end{align}
The extrema follow from the range of each linear phase, and $0\preceq Q_-\preceq Q$. Only the lower Hessian bound is needed in \eqref{eq:second}. The residual-gradient matrix $M_\tau$ requires both sides.

For joint amplitude and phase uncertainty, each harmonic includes a factor $f_e(y)=\prod_i(1+\epsilon y_i)^{m_{ei}}$, where $m_{ei}\in\{0,1,2\}$, $|y_i|\le1$, and $0\le\epsilon<1$. Here $y$ and $\widetilde p$ denote normalized amplitude and phase deviations. We multiply each phase-block term in \eqref{eq:onecurv} by $\max f_e$ over the cell. Diagonal additions bound the amplitude and mixed derivatives using $2|ab|\le a^2+b^2$. This retains the phase cross terms. The supplementary material gives the entrywise construction for both curvature bounds.

\paragraph{Inverse threshold design} For a fixed action, let $m=G(z,u)-\Gamma\ge0$ and scale $Q_-$ to physical gain units. Let $P_0$ be a polytope symmetric about zero. For each vertex $v$, set $\gamma_v=|\nabla G(z,u)\T v|$ and $\chi_v=v\T Q_-v/2$. Concavity and symmetry imply that the quadratic lower bound meets the threshold throughout $r_{\rm unc}P_0$ if and only if every vertex satisfies
\[
 m-\gamma_v r_{\rm unc}-\chi_vr_{\rm unc}^2\ge0.
\] The largest certified radius is
\begin{equation}
 r_{\rm unc,*}(u)=\min\Bigl\{\bar r_{\rm unc},\min\limits_{v\in\vertx P_0}\frac{2m}{\gamma_v+\sqrt{\gamma_v^2+4\chi_v m}}\Bigr\},\label{eq:inverse_radius}
\end{equation}
where $\bar r_{\rm unc}$ limits the radius to the region on which the fixed enclosure holds. The fraction is $+\infty$ if $\gamma_v=\chi_v=0$ and zero if $m=0$ with $\gamma_v+\chi_v>0$. For a required sequence of tunnel stations, the smallest station radius limits each action. Maximizing this minimum over the available actions gives the tolerable state error for that sequence. This radius concerns channel uncertainty at the sampled stations. A bound on distance between stations would require spatial derivatives.

\section{Prediction of the Next Operating Region}
The controller uses two regions for different decisions. The \emph{hard region} contains all endpoints allowed by the assumed transition limits. The \emph{forecast region} ranks candidate actions using the predicted state. In the group study the predictor uses the last $N_h=6$ two-coordinate observations to estimate a one-step increment. We add this increment to $z$ and clip the predicted endpoint $\hat z$ to the hard region
\begin{equation}
 E=\mathcal Z\cap[z-\delta,z+\delta].
                                                               \label{eq:reach}
\end{equation}
Here $\mathcal Z$ is the state domain and $\delta$ contains the maximum change in each coordinate per slot. We compare three predictors. Constant velocity extrapolates the last increment. Polynomial ridge regression uses quadratic features of the observation history. A multilayer perceptron (MLP) uses 12 inputs, two hidden layers of 48 and 32 rectified linear units, and two linear outputs. As in channel prediction with aging \cite{yuan}, the learned model predicts the state. The controller constructs the gain bounds separately for each action. All comparisons use the same histories and fixed predictor coefficients.

For each calibration trajectory $q$, take one endpoint and form the score $e_q=\max_j |z_{q,j}-\hat z_{q,j}|/\delta_j$. With $N_{\rm cal}$ calibration trajectories and a target error rate $\alpha_{\rm cal}$, let $r_c$ be the ordered score at rank $\lceil(N_{\rm cal}+1)(1-\alpha_{\rm cal})\rceil$ or $+\infty$ if this rank exceeds $N_{\rm cal}$. The forecast and gradient regions are
\begin{align}
 \widehat E &= E\cap[\hat z-r_c\delta,\hat z+r_c\delta],\\
 \widehat K &= \operatorname{box}(\{z\}\cup\widehat E).
\end{align}
The box $\widehat K$ contains every segment from $z$ to a forecast endpoint, even when $z\notin\widehat E$. The displacement rectangle is $\widehat E-z$. Under exchangeability, split conformal calibration gives marginal containment of a new endpoint at the stated level \cite{conformal}. Simultaneous containment across receivers or slots would require joint calibration or an allocated error budget. A change in the motion law can reduce containment. The hard-region test depends only on the transition limits.

\section{Group Coverage Control}
\subsection{Choosing a common IOS action}
For each $u$, the controller computes $G_{\rm grp}(u)=\min_i\underline G_i(u)$ over the hard region using \eqref{eq:floor}. Let $\widehat G_{\rm grp}(u)$ denote the corresponding forecast bound. Without prediction, the controller maximizes $G_{\rm grp}(u)$. With prediction, it first forms the set
\[
 \mathcal A_{\rm safe}=\{u:G_{\rm grp}(u)\ge\Gamma\}.
\]
If the set is nonempty, the controller maximizes $\widehat G_{\rm grp}(u)$ over $\mathcal A_{\rm safe}$. Otherwise, it ranks all actions by $\widehat G_{\rm grp}(u)$ and records the decision as uncertified. The first action in the stated order breaks ties.

The hard bounds determine whether at least one action guarantees coverage. Changing the predictor can change the selected action and the ACR, but it leaves the GCR unchanged for a fixed set of hard bounds. This distinction also applies when the forecast misses the next state, provided the transition satisfies \eqref{eq:reach}.

\subsection{Direct gradient and channel benchmarks}
The joint polygon permits a direct calculation of the largest signed loss,
\[
 H_J=\max_{d\in\vertx P}\max_{w\in\vertx W_J}[-(\mu+w)\T d].
\]
To isolate the cost of a symmetric residual bound, let $\sigma_J(d)=\max_{w\in W_J}w\T d$. Each feasible matrix width is even in $d$ and dominates both $\sigma_J(d)$ and $\sigma_J(-d)$. The minimum of the widths has the same property. For the joint bank this gives
\begin{align}
 H_J&\le H_{\rm sym}\le\beta_{\rm bank},\\
 H_{\rm sym}&=\max_{d\in\vertx P}\{-\mu\T d+
        \max[\sigma_J(d),\sigma_J(-d)]\}.
 \label{eq:symceiling}
\end{align}
Convexity of the support functions makes the corners of $P$ sufficient. Thus the number of pairs certified using $H_{\rm sym}$ is an upper bound for the number certified by any matrix bank with the same polygon, center, and displacement region.

Direct gradient support goes one step further. At each corner $d$ of $P$, we maximize $-d\T\nabla g$ over $K$ using \eqref{eq:jointgrad}. This removes the polygon approximation. The largest of these values is exact for the gradient image, although a single displacement need not encounter the maximizing gradient along its entire segment.

When the full channel function is available, we can instead minimize the gain itself. For $E=[a_l,a_h]\times[p_l,p_h]$, $a_l\ge0$, and $C\ne0$, define
\[
\begin{aligned}
 c_{\min}&=\min_{p_l\le p\le p_h}\cos(\psi+\pi(p+u)),\\
 a_*&=\clip\!\left(-\rho c_{\min}/|C|^2,\,a_l,a_h\right),\\
 G_{\min}&=|B|^2+|C|^2a_*^2+2\rho a_*c_{\min}.
\end{aligned}
\]
Here $\clip$ restricts its first argument to the indicated interval. Nonnegative amplitude permits minimization over phase first. The remaining quadratic in $a$ is convex. If $C=0$, $G_{\min}=|B|^2$. Each method uses the same endpoint regions, action set, and ranking rule.

The direct channel minimum gives the tightest test for this model. The matrix has a different use when the controller has a verified derivative enclosure but lacks a tractable formula for the channel minimum. It can test other displacement sets and report how much uncertainty each action can tolerate.

\subsection{Reuse within a fixed region}
For fixed $u$ and $z\in K$, a single matrix $F_T$ fitted on $K$ can serve several endpoint rectangles $E_q\subseteq K$. The gain bound is
\begin{equation}
 \underline G_M(E_q)=\kappa\left[g(z)-\max_{d\in\vertx(E_q-z)}
 \{-\mu\T d+q_{F_T}(d)\}\right]_+ .
 \label{eq:reuse}
\end{equation}
Only four corners enter each query, regardless of the number of gradient vertices. This expression uses a fixed matrix. For a bank, the switching points in Theorem~\ref{th:sector} must also be checked. Any cost comparison must include the initial fit and each refresh when the coefficients or enclosure change.

\section{Evaluation Design}
The group experiment compares bounds for the same channel, observations, and prediction histories. The route experiments then examine how second-order curvature changes the length of a consecutive sequence of covered stations. We report the results separately because the two experiments use different channel and control models.
\subsection{Geometry, links and temporal data}
\begin{figure}[!t]
 \centering\includegraphics[width=\columnwidth]{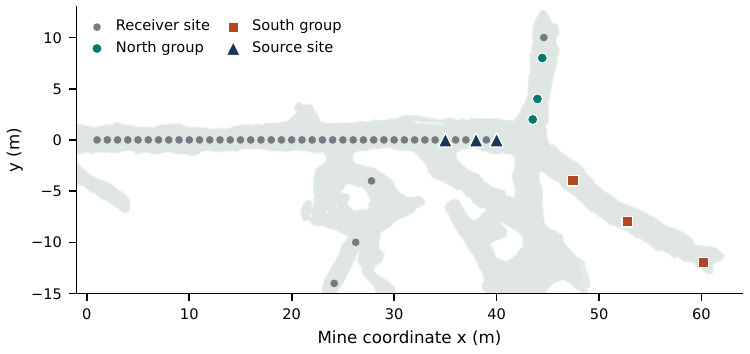}
 \caption{Plan view of the measured mesh in the evaluated part of the tunnel. Source sites 35, 38 and 40 lie along the main gallery. Three north-branch and three south-branch sites form the receiver groups. Coordinates follow the source dataset \cite{dataset}.}
 \label{fig:mine}
\end{figure}

Fig.~\ref{fig:mine} shows the public mine-tunnel geometry \cite{dataset}. The mesh contains 12,719 vertices and 25,407 triangular faces. At 3993.6~MHz, the shooting and bouncing rays method in MATLAB yielded 3,880 paths with up to four specular reflections and no diffraction. Each of three source locations serves 49 other sites. Of the 147 links, 138 have a resolved path. Six have only one path or a negligible coherent remainder, leaving 132 two-component links. We exclude the nine unresolved links because their gains are unknown.

The group study uses $\mathcal Z=[0.2,1]\times[-0.5,0.5]$, $\delta=(0.16,0.20)\T$, and the common offsets $u\in\{-0.5,0,0.5\}$ in that order. We fix the two design directions in \eqref{eq:full} at $(1,0)\T$ and $(1,1)\T/\sqrt{2}$ with equal weights. The joint polygon uses eight equally spaced strip directions.

The rectangular comparison uses 528 local reachable rectangles. For group control, source 40 serves northern receivers 41--43, while sources 38 and 40 each serve southern receivers 45--47 in separate tests. Each synthetic trajectory has six initial history samples and 18 scored endpoints. We evaluate the same slots at five channel power-gain thresholds from $-105$ to $-65$~dB in 10-dB steps, with $\Gamma=10^{T_{\rm dB}/10}$.

The predictors are trained on nominal synthetic motion. The MLP uses 240 training trajectories (13,920 windows) and 320 independent calibration endpoints at a nominal 95\% level. A shifted motion generator changes velocity persistence, reversals, and acceleration. The development set contains 12 group trajectories. The independent temporal test uses 12 new trajectories for each of the three source--group pairs under each of the two motion laws, giving 72 trajectories. The links, predictors, actions, and matrix algorithms remain fixed.

\subsection{Numerical checks and statistical comparisons}
The scalar reference uses the largest Euclidean gradient norm on the enclosure. We also consider diagonal scaling that minimizes the mean squared width for uniform displacements on a rectangle. The supplementary material gives the scaling for noncentered rectangles. The full minimum-trace reference uses the same vertex constraints as \eqref{eq:full} with the trace objective in \cite{hokanson}.

We check the two-direction fit with an independent interval-feasibility solver. A separate calculation intersects each rectangle edge with the switching quadratic in Theorem~\ref{th:sector}. For Theorem~\ref{th:contact}, eliminating one diagonal entry gives an independent scalar feasibility test. Endpoint and vertex comparisons use a normalized tolerance of $10^{-10}$.

For paired 95\% bootstrap confidence intervals, we resample complete trajectories or episodes 10,000 times and take the 2.5th and 97.5th percentiles of the mean differences. In the group study, we resample within each combination of receiver group and motion law, keeping all slots and thresholds together. For intermittent CSI, we resample the 12 paired episode means for each update period. The intervals describe variation under the synthetic motion models with the spatial channels held fixed.

\section{Numerical Results and Discussion}
\subsection{Guaranteed and achieved group coverage}
The 72 test trajectories yield 1,296 group slots, 6,480 threshold-slot pairs, and 11,664 hard link--action regions. Table~\ref{tab:holdout} separates the coverage guaranteed before the next state is observed from the coverage achieved at that state. Compared with rectangular ADDL-M, the joint trace bank reduces the mean loss bound by 7.7\% and raises the guaranteed count from 2,354 to 2,533. The increase is 2.76 percentage points (paired 95\% interval $[1.59,4.15]$), or 7.6\% relative to the rectangular result.

The change in the guarantee did not increase achieved coverage with the MLP. The two methods selected different actions in 115 of the 6,480 pairs, yet the same 3,425 pairs met the threshold in both cases. The bank therefore certifies 179 additional cases without changing which pairs receive service.

\begin{table*}[!t]
\caption{Group coverage on 6,480 threshold-slot pairs. Loss is the mean bound on normalized gain loss over the hard regions. GCR and ACR are percentages. The symmetry ceiling applies to the fixed joint enclosure and center.}
\label{tab:holdout}\centering\small
\begin{tabular*}{\textwidth}{@{\extracolsep{\fill}}lrrrrrrr@{}}\toprule
 & Loss (\%) & \multicolumn{2}{c}{Guaranteed coverage} & \multicolumn{4}{c}{ACR (\%) by predictor}\\
 \cmidrule(lr){3-4}\cmidrule(l){5-8}
 Method & & Pairs & GCR (\%) & None & Velocity & Polynomial & MLP\\\midrule
 Rectangular ADDL-M & 23.73 & 2,354 & 36.33 & 49.32 & 52.87 & 52.95 & 52.85\\
 Joint diagonal & 23.04 & 2,391 & 36.90 & 49.46 & 52.87 & 52.96 & 52.85\\
 Joint full minimum trace & 21.98 & 2,529 & 39.03 & 49.60 & 52.87 & 52.96 & 52.85\\
 Joint two-direction bank & 22.52 & 2,479 & 38.26 & 49.54 & 52.87 & 52.96 & 52.85\\
 Joint finite trace bank & 21.90 & 2,533 & 39.09 & 49.60 & 52.87 & 52.96 & 52.85\\
 Symmetric support ceiling & 21.74 & 2,541 & 39.21 & -- & -- & -- & --\\\midrule
 Direct polygon support & 21.33 & 2,592 & 40.00 & 49.66 & 52.87 & 52.96 & 52.87\\
 Direct gradient support & 21.28 & 2,592 & 40.00 & 49.66 & 52.87 & 52.96 & 52.87\\
 Direct channel minimum & 13.05 & 3,278 & 50.59 & 52.72 & 53.18 & 53.23 & 53.24\\\bottomrule
\end{tabular*}

\end{table*}

The full minimum-trace matrix certifies 138 more pairs than the joint diagonal. Selecting between these matrices adds just four pairs to the full-matrix count. The bank tightens the diagonal bound in 53.3\% of the hard regions, but an additional guarantee requires the weakest link to cross a threshold for at least one action. The bank reaches 99.7\% of the symmetric support ceiling in \eqref{eq:symceiling}.

Direct polygon and gradient support each guarantee 2,592 pairs. The direct channel minimum guarantees 3,278. It exploits the full amplitude--phase dependence of \eqref{eq:channel}, including how the gradient varies along a segment. Every guaranteed pair met its threshold in the test.

\paragraph{Example of an IOS decision} Consider the first test case in which the joint trace bank certifies coverage and its full matrix alone does not. Source 40 serves receivers 41--43 at a threshold of $-75$~dB. For $u=-0.5$, the group lower bound divided by $\Gamma$ is 0.917 with the rectangular matrix, 0.997 with the joint full matrix, and 1.004 with the bank. The bank gives 0 and 0.413 for $u=0$ and $u=0.5$, respectively. It therefore certifies only the $-90^\circ$ setting. Direct minimization also certifies the zero-phase setting, with a ratio of 1.139. This example shows how a small change in the bound can alter the admissible actions.

\paragraph{Numerical accuracy} Over 46,656 hard and forecast regions, the finite trace solver returned feasible candidates with a maximum normalized optimality gap of $2.0\times10^{-11}$. In a separate check on 96 polygons, 94 numerical optimizations converged. The maximum scaled trace difference was $1.8\times10^{-10}$. Independent edge checks on 528 regions agreed within $4.8\times10^{-15}$.

\subsection{Effect of centering, matrix selection and prediction}
On the 1,080 development pairs, signed centering raises GCR from 26.9\% to 37.6\%, a relative increase of about 39.8\%. The contact and fallback rules add 0.2 percentage points. The diagonal contact test is exact in 419 of 528 local regions (79.4\%). The sector rule tightens the fixed-matrix bound in 49 regions (9.3\%). Checking corners alone underestimates the maximum in 23 regions (4.4\%). Eight strip directions reduce the total enclosure area by 41.3\% and the mean signed support bound by 7.3\% relative to the gradient box.

On the independent test, forecasting raises the ACR of the joint trace bank from 49.60\% to 52.85--52.96\% (Table~\ref{tab:holdout}). The three predictors give similar coverage despite different forecast errors. Under shifted motion, the forecast region contains 55.81\% of the endpoints with the MLP and 88.73\% with constant velocity. This difference illustrates why the controller uses the hard region to certify coverage and the forecast to rank actions.

\subsection{Matrix construction and direct evaluation costs}
Table~\ref{tab:jointtime} compares single-threaded implementations after warm-up. The finite solver and sequential least-squares programming (SLSQP) solve the same minimum-trace problem using Numba and SciPy, respectively.
\begin{table}[!t]
\caption{Median time per batch of 528 regions. The development fits and direct methods use seven trials. Matched banks use eleven trials.}
\label{tab:jointtime}\centering\footnotesize
\begin{tabularx}{\columnwidth}{@{}Xr@{}}\toprule
 Method & Time (ms)\\\midrule
 \multicolumn{2}{@{}l}{\emph{Full matrix fit, development set}}\\
 SLSQP minimum trace & 652.37\\
 Finite minimum trace & 9.38\\\midrule
 \multicolumn{2}{@{}l}{\emph{Regional bounds, development set}}\\
 Joint two-direction bank & 57.85\\
 Joint finite trace bank & 37.25\\
 Direct polygon support & 5.44\\
 Direct gradient support & 0.49\\
 Direct channel minimum & 0.09\\\midrule
 \multicolumn{2}{@{}l}{\emph{Regional bounds, independent test}}\\
 Joint two-direction bank & 58.19\\
 Joint finite trace bank & 37.31\\\bottomrule
\end{tabularx}

\end{table}
The finite solver reduces the measured fitting time by 98.6\% relative to SLSQP. Including enclosure construction, matrix fitting, feasibility checks, and evaluation, the trace bank reduces the independent-test time by 35.9\% relative to the two-direction bank.

For a single rectangular query in the two-component model, direct channel minimization gives both the tightest bound and the lowest batch time. A fitted matrix describes directional tolerances and can be reused while its enclosure remains valid. The repeated-query tests did not show an overall time advantage once fitting was included. These timings exclude CSI acquisition, prediction, and actuation.

\subsection{Distributed-IOS coverage under uncertainty}
We next consider a single configuration shared by consecutive stations along a tunnel route. We distinguish a coupled-channel surrogate from a model that adds fields simulated for individual panels. In both studies, coverage extent is the distance to the last station before the first failure in the ordered sample sequence. HC denotes the single-anchor gradient-box Lipschitz matrix based on \cite{hokanson}.
\begin{figure*}[!t]
\centering\includegraphics[width=\textwidth]{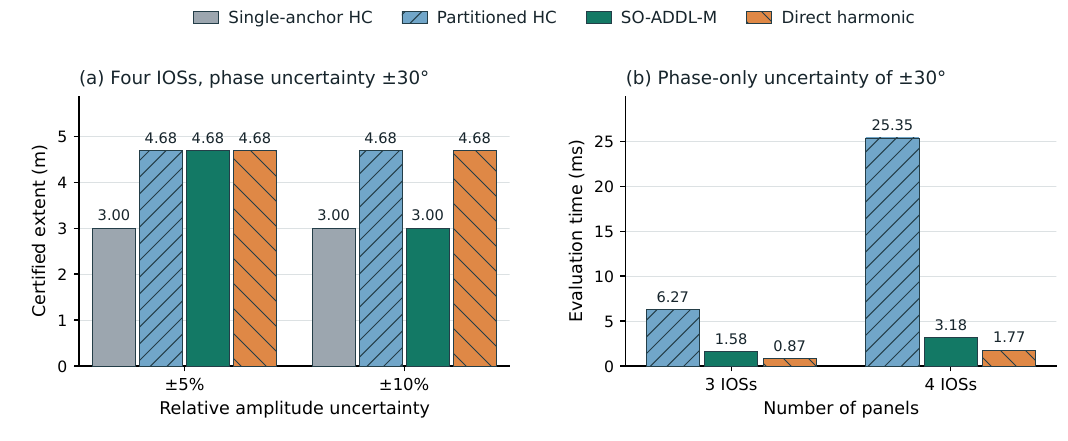}
\caption{Distributed-IOS surrogate at a $-95$~dB gain threshold. (a) Certified extent over consecutive sampled stations with four IOSs and $\pm30^\circ$ phase uncertainty. (b) Median time to evaluate three fixed actions for each panel count in 11 trials after warm-up. All three methods in (b) certify 4.68~m under phase uncertainty alone. Action search and CSI acquisition are excluded.}
\label{fig:distributed}
\end{figure*}
\paragraph{Coupled-channel surrogate} Three or four distinct panels are placed near the north-branch junction in the mine geometry. Of 1,007 stations along the 9.01-m route, 995 have a resolved background channel. The surrogate is
\begin{equation}
 h_j(\boldsymbol y,\boldsymbol{\widetilde p},\boldsymbol u)=B_j+\sum_{\ell} C_{j\ell}\prod_{i\in\mathcal P_\ell}u_i(1+\epsilon y_i)e^{\mathrm j\delta_\phi \widetilde p_i},\label{eq:network}
\end{equation}
where $\mathcal P_\ell$ contains one or two panel indices. The normalized amplitude and phase deviations satisfy $|y_i|,|\widetilde p_i|\le1$. The phase uncertainty is $\delta_\phi=\pi/6$ radians. The coefficients retain a reference-panel field and approximate single- and two-panel coupling through geometry and visibility. The action vector $\boldsymbol u$ contains relaxed complex controls $|u_i|\le1$. Expanding $\widetilde g_j=|h_j|^2/\Gamma$, with $\Gamma=10^{-9.5}$, gives the harmonics of the second-order construction. For a shared fixed action with lower bounds $\underline{\widetilde g}_j(\boldsymbol u)$ and a set of resolved stations $\mathcal J$, the continuous-control design objective is
\begin{equation}
 \begin{aligned}\max_{\boldsymbol u,k}\ &s_k\\ \text{s.t. } &|u_i|\le1,\ \{1,\ldots,k\}\subseteq\mathcal J,\\ &\min_{j\le k}\underline{\widetilde g}_j(\boldsymbol u)\ge1.\end{aligned}\label{eq:prefix}
\end{equation}
Here $s_k$ is the distance to station $k$. We allow a zero-length prefix. We evaluate \eqref{eq:prefix} over a common finite set of actions. For each of six scenarios, local amplitude--phase searches use the same starting actions and at most 20 SLSQP iterations per target prefix of 529 or 530 stations. This gives four candidate actions per scenario, 24 in total. We evaluate every method on the same four candidates for that scenario.

Partitioned HC bisects the uncertainty region cyclically, giving up to four intervals per active coordinate and a prefix cap of 530 stations. The direct harmonic bound minimizes each power harmonic separately. SO-ADDL-M uses the one-sided curvature bound. The combined bound retains the larger of the first- and second-order lower bounds when both are available.

Fig.~\ref{fig:distributed}(a) shows that, with four IOSs and $\epsilon=0.05$, SO-ADDL-M increases the certified sampled extent from 3.00 to 4.68~m relative to single-anchor HC, an increase of 55.9\% using unrounded distances. Partitioned HC and the direct harmonic bound also reach 4.68~m. At $\epsilon=0.10$, both maintain this extent, whereas SO-ADDL-M and single-anchor HC certify 3.00~m.

For the same four-panel action at $\epsilon=0.05$, the first station where single-anchor HC fails has normalized lower bounds of 0.78 for HC, 1.08 for SO-ADDL-M, and 1.13 for the direct harmonic bound. The threshold is one. On a symmetric unit box, the largest sampled vertex-gradient $\ell_1$ norm lower-bounds the worst loss allowance required by any unsigned gradient matrix at that anchor. Across the four candidates, this limits the normalized gain bound to 0.94. Retaining the signed slope and the curvature of the phase differences allows the second-order bound to pass this station.

Under phase uncertainty alone, SO-ADDL-M reduces evaluation time by 74.8\% and 87.5\% for three and four panels, respectively, relative to partitioned HC at the same sampled extent. Direct harmonic evaluation is faster for both panel counts (Fig.~\ref{fig:distributed}(b)).

\paragraph{Isolated-panel fields} We simulated four distinct $20\times20$~cm panels, each with 100 connected loads, at 3993.6~MHz. We add the equivalent-current fields from isolated-panel CST Studio Suite simulations to the four-reflection ray-traced background. The model assumes unobstructed illumination and nominal feed phase. It omits coupling between installed panels and wall reillumination. The two solvers lack an absolute phase calibration.

The two native ON/OFF patterns give nearly the same sampled extent as the bare channel. To examine the sensitivity to phase control, we multiply each native field by $e^{\mathrm j2\pi k/K_\phi}$, $k=0,\ldots,K_\phi-1$, without changing its amplitude. These extra phase offsets are hypothetical. Each panel has $2K_\phi$ candidate states, and the selected configuration is common to all stations.

On the original grid of 709 resolved stations, we set the target extent to 6.31~m. With $K_\phi=8$, \eqref{eq:inverse_radius} yields allowable phase half-widths of $7.01^\circ$ with three panels and $10.99^\circ$ with four panels, rounded down to two decimal places. These values use fixed amplitudes and a curvature enclosure valid up to $30^\circ$.

Adding 45 ray-traced locations gives a 754-station grid. The bare channel reaches 3.01~m, and the native binary settings reach essentially the same distance. With eight assumed phase offsets and $\pm10^\circ$ phase error, SO-ADDL-M and the direct pairwise bound both certify 4.69~m for either panel count, 55.8\% above the bare channel. For four panels, SO-ADDL-M certifies this extent for 783 configurations, compared with 540 for the pairwise bound.

For four panels at $\pm10^\circ$, the certificate covers 6.31~m on the original grid but only 4.69~m after the extra stations are included. Linear interpolation also gives a spurious low gain at one probe, and increasing the reflection order from four to six changes modeled gain by up to 36.3~dB at the 55 probe sites. Establishing coverage between stations would require a spatial bound and calibration of the installed channel.

\subsection{Coverage under intermittent CSI}
We use the 754-station model with four panels and $K_\phi=2$. The assumed phase offsets are $0$ and $\pi$ for each native pattern, giving $4^4=256$ joint actions. All policies know the offline spatial channel. The time-varying quantities are the four panel phase offsets and the background amplitude.

Each of 12 independent synthetic episodes contains 32 slots. The initial panel phases are uniform on $[-\pi,\pi]$, and each phase changes by an independent uniform increment in $[-2^\circ,2^\circ]$ per slot. At each update the controller observes the current background amplitude and the panel phases with uniform errors in $[-1^\circ,1^\circ]$. The background amplitude is constant in the bounded-drift test. For an update period of $T_{\rm CSI}$ slots, the controller holds the action fixed and uses a phase half-width of $1+2(T_{\rm CSI}-1)$ degrees. The four- and eight-slot periods therefore give half-widths of $7^\circ$ and $15^\circ$, respectively.

All policies with intermittent CSI use the same observations and codebook. They maximize the number of consecutive covered stations and break ties using the minimum nominal gain over the prefix. The full-state reference observes the true state and chooses an action in every slot. The stale nominal policy ignores the error in the most recent observation and subsequent drift.

\paragraph{Direct comparisons} The first-order bound uses the maximum absolute partial derivatives of the power harmonics over the phase box. The pairwise bound minimizes each cross term separately. These minima can occur at different phase errors. Direct projection instead uses the direction of the estimated complex field. At a fixed station and action, write $h_0=b+\sum_i c_i^{\rm p}$, where $b$ is the observed background field and $c_i^{\rm p}$ includes the selected control and estimated phase. All fields here are normalized by $\sqrt{\Gamma}$. Let $\omega=e^{-\mathrm j\arg h_0}$, with $\omega=1$ if $h_0=0$. For phase errors $|e_i|\le r_\phi$ in radians, $h=b+\sum_i c_i^{\rm p}e^{\mathrm j e_i}$ satisfies
\[
\begin{aligned}
 \alpha_i^{\rm p}&=\min\{\pi,|\arg(\omega c_i^{\rm p})|+r_\phi\},\\
 |h|^2&\ge\left[\Re(\omega b)+\sum_i|c_i^{\rm p}|\cos\alpha_i^{\rm p}\right]_+^2 .
\end{aligned}
\]
This follows by minimizing each real projection and using $|h|\ge[\Re(\omega h)]_+$. Terms with zero magnitude contribute zero. All bounded policies also use the same reverse-triangle lower bound $[|b|-\sum_i|c_i^{\rm p}|]_+^2$.
\begin{table}[!t]
\caption{Mean realized sampled extent (m) under bounded drift. Each update period uses the same 12 episodes of 32 slots.}
\label{tab:partial}\centering\footnotesize
\begin{tabularx}{\columnwidth}{@{}Xrr@{}}\toprule
Method & $T_{\rm CSI}=4$ & $T_{\rm CSI}=8$\\\midrule
Full-state nominal reference & 3.79 & 3.79\\
Stale nominal & 3.75 & 3.73\\\midrule
First-order gradient-box bound & 3.29 & 3.12\\
Direct pairwise bound & 3.32 & 3.12\\
Direct projection bound & 3.47 & 3.19\\
SO-ADDL-M & 3.47 & 3.12\\\bottomrule
\end{tabularx}

\end{table}
\paragraph{Effect of the update period} With four-slot updates, the mean realized sampled extent increases from 3.29~m for the first-order bound to 3.47~m for SO-ADDL-M (Table~\ref{tab:partial}). The paired mean difference is 0.18~m, or about 5.5\%, with a 95\% bootstrap confidence interval of $[0,0.490]$~m. SO-ADDL-M improves the episode mean in three episodes and ties in nine. The mean difference from the pairwise bound is 0.14~m (4.3\%), with an interval of $[0,0.385]$~m. Both intervals include zero.

Direct projection and SO-ADDL-M give the same realized extent in all 384 slots at $T_{\rm CSI}=4$. At $T_{\rm CSI}=8$, SO-ADDL-M and the first-order bound both reach 3.12~m. Direct projection reaches 3.19~m, improving two episode means and tying the other ten. The paired difference in favor of projection is 0.07~m (95\% interval $[0,0.175]$~m). All intermittent policies use 96 updates at the shorter period and 48 at the longer period.

\paragraph{Sensitivity to blockage} The stale nominal policy achieves a longer mean extent but overstates the covered prefix in seven slots at $T_{\rm CSI}=4$ and four at $T_{\rm CSI}=8$. None of the bounded methods overstates the extent under bounded drift. In a separate test, the background power drops by 10~dB for six slots without warning. This change lies outside the phase-only uncertainty region. SO-ADDL-M, direct projection, and the pairwise bound each overstate the prefix in 18 of 384 slots (4.7\%) with four-slot updates and 44 of 384 slots (11.5\%) with eight-slot updates.
\section{Conclusion}
The signed gain bound separates the effect of the displacement direction from the uncertainty in the gradient. On the tested mine links, enclosing the two derivatives jointly raises guaranteed group coverage by 7.6\% relative to rectangular ADDL-M. The achieved coverage with the MLP remains 52.85\%. For this two-component channel, direct minimization gives the highest guaranteed ratio, 50.59\%, at the lowest computational cost. Inverting the second-order bound gives the controller a state-error tolerance for each action and threshold.

In the four-panel surrogate, SO-ADDL-M certifies the same 4.68~m as partitioned HC at $\pm5\%$ amplitude and $\pm30^\circ$ phase uncertainty. Its extent falls to 3.00~m when amplitude uncertainty doubles. With intermittent CSI and the assumed phase codebook, direct projection matches SO-ADDL-M at four-slot updates and achieves a longer mean extent at eight-slot updates. The native binary patterns provide little gain over the bare channel. Verifying the additional phase states and measuring the channel between stations are the next steps toward assessing continuous tunnel coverage.

\IEEEtriggeratref{13}

\end{document}